\documentclass[%
 aip,
 amsmath,amssymb,
 reprint,%
]{revtex4-1}

\usepackage{graphicx}
\usepackage{dcolumn}
\usepackage{bm}

\usepackage[utf8]{inputenc}
\usepackage[T1]{fontenc}
\usepackage{mathptmx}
\usepackage{etoolbox}
\usepackage{float}
\makeatletter
\let\newfloat\newfloat@ltx
\makeatother

\usepackage{algorithm}
\usepackage{algpseudocode}
\usepackage{xcolor}

\newcommand{\Z}{\mathbb Z}
\newcommand{\T}{\mathbb T}
\newcommand{\p}{\bm p}
\newcommand{\q}{\bm q}
\newcommand{\tgt}{\bm t}
\newcommand{\tht}{\bm\Theta}
\newcommand{\bvec}{\bm b}
\newcommand{\one}{\bm 1}
\newcommand{\diag}
{\operatorname{diag}}

\graphicspath{ {./figures/} }

\makeatletter
\def\@email#1#2{%
 \endgroup
 \patchcmd{\titleblock@produce}
  {\frontmatter@RRAPformat}
  {\frontmatter@RRAPformat{\produce@RRAP{*#1\href{mailto:#2}{#2}}}\frontmatter@RRAPformat}
  {}{}
}%
\makeatletter
\renewcommand{\fnum@algorithm}{\fname@algorithm~\thealgorithm}
\makeatother
\makeatother
\begin{document}

\preprint{AIP/LPC}

\title[Lattice phase cycling]{Lattice phase cycling}

\author{J. Haslehurst}
 \affiliation{School of Chemistry and Chemical Engineering, University of Southampton, SO17 1BJ UK}
\author{C. Bengs}
 \email{C.Bengs@soton.ac.uk}
\affiliation{School of Chemistry and Chemical Engineering, University of Southampton, SO17 1BJ UK}

\date{\today}

\begin{abstract}
The ability of nuclear magnetic resonance (NMR) spectroscopy to probe the structure and dynamics of molecular systems relies in large part on the targeted manipulation and observation of spin coherences. Many NMR experiments therefore require the selection of specific coherence transfer pathways and the suppression of unwanted signal contributions. Phase cycling provides a general approach to achieving such signal filtration, but conventional nested phase cycles often require a prohibitively large number of acquisitions as the complexity of the experiment increases. Cogwheel phase cycling offers a more efficient alternative, although the construction of suitable cycles is a challenging task. Here, we introduce lattice phase cycling (LPC), a generalisation of cogwheel phase cycling in which coherence transfer pathway selection is formulated as a geometrical problem involving integer lattices. This formulation provides a direct and systematic route to the construction of phase cycles without the need for numerical searches.
We show that lattice phase cycling generates mathematically optimal phase cycles for coherence transfer pathway selection under conditions commonly considered in NMR such that no phase cycle of any kind, whether nested, cogwheel, or otherwise, can achieve the same coherence pathway selection in fewer acquisitions. Lattice phase cycles are therefore never longer than conventional nested or cogwheel phase cycles, and in some cases strictly shorter than both.
\end{abstract}

\maketitle

\section{\label{sec:intro}Introduction}
The ability to selectively observe signals associated with particular spin coherence transfer pathways is central to the design of nuclear magnetic resonance (NMR) experiments~\cite{Warren1979,Suter1988,Frydman1995,VanBeek2005}. Among the various methods developed for this purpose, phase cycling is one of the most widely applicable~\cite{Levitt2008,Keeler2010}, with its theoretical foundations established independently by Bodenhausen, Kogler and Ernst and by Bain~\cite{Bodenhausen1984,Bain1984}. As described in more detail below, phase cycling involves systematic variation of the radiofrequency (RF) and receiver phases between acquisitions, so that desired signal contributions are retained while unwanted ones cancel. This approach lends itself not only to coherence transfer pathway selection but also to the suppression of experimental artefacts and the compensation of pulse imperfections~\cite{Bodenhausen1977,LevittSupercycles1982}. Owing to their generality, the principles of phase cycling have also found applications beyond NMR, notably in pulsed electron paramagnetic resonance (EPR) and multidimensional optical spectroscopy~\cite{Gemperle1990,Tian2003,Tan2008}, where cogwheel schemes have recently been adopted as well~\cite{Jayachandran2022, Jayachandran2024}.
\newline\indent
In conventional phase cycling, the phases of individual pulse sequence blocks are varied independently in a nested 
fashion. Although this approach is straightforward, the number 
of acquisitions required to complete the phase cycle may become 
exceedingly large for experiments involving multiple coherence 
transfer steps~\cite{Ollerenshaw2000,jerschowCalculationCoherencePathway2003}. 
This limitation was one of the motivations for the development 
of coherence transfer pathway selection using pulsed magnetic 
field gradients, whose introduction has greatly benefited 
liquid-state NMR spectroscopy, particularly the study of 
proteins~\cite{Bax1992,Kay1992,Kay1995,Pervushin1997}. Although gradient-based 
selection can substantially reduce or even eliminate the need 
for phase cycling, it is not without limitations. Gradient 
pulses and associated recovery delays increase the duration 
of pulse sequences, while finite gradient strengths, spatial inhomogeneities and diffusion may compromise 
experimental performance~\cite{Kontaxis1994,Czisch1996,Zuckerstaetter2007}. Moreover, the application of 
pulsed magnetic field gradients in solid-state NMR, particularly 
under magic-angle spinning (MAS), is subject to additional 
instrumental and spin-dynamical constraints~\cite{Maas1999,
Martin2019,Fischbach2003,Fyfe1997}. Phase cycling consequently remains an essential tool for
coherence transfer pathway selection in solid-state
NMR. More efficient phase cycling schemes may 
therefore be beneficial in a variety of experimental settings, 
either in isolation or in combination with pulsed magnetic 
field gradients.
\newline\indent
A significant advance in this direction was the introduction 
of cogwheel phase cycling by Levitt, Madhu and 
Hughes~\cite{Levitt2002}, in which the phases of several pulse sequence blocks are incremented simultaneously. Cogwheel 
phase cycling can achieve the same coherence transfer pathway 
selectivity as conventional nested phase cycling with 
considerably fewer acquisitions, as demonstrated in both 
solid-state and liquid-state NMR 
experiments~\cite{Ivchenko2003,Hughes2004,Zuckerstaetter2006,
Zuckerstaetter2007,Millot2010}.
However, the identification of suitable 
cogwheel phase cycles has traditionally relied on numerical 
searches~\cite{Hughes2004, jerschowCalculationCoherencePathway2003}. From such searches, Hughes, Carravetta and Levitt~\cite{Hughes2004} distilled conjectures for the length of the shortest cogwheel cycle and for the corresponding winding numbers. Important theoretical progress was subsequently made by Miloushev and Palmer~\cite{Miloushev2018}, who developed an analytical construction of optimal cogwheel phase cycles, derived these conjectures and established optimality subject to a coprimality condition, noting a formal connection to lattice reduction. This condition and the restriction to a single phase counter raise the question of whether more efficient phase cycling schemes may be obtained by considering more general phase relationships.
\newline\indent In this paper, we address this question by introducing lattice phase cycling (LPC), a generalisation of nested and cogwheel phase cycling based on a geometrical representation of coherence transfer pathways. From a group-theoretical perspective, cogwheel phase cycling may be understood in terms of cyclic groups, whereas LPC extends this concept to more general finite Abelian groups. In practical terms, this corresponds to introducing several independent phase counters, each of which may simultaneously increment the phases of multiple pulse sequence blocks. This formulation reduces the design of phase cycles to the construction of integer lattices with appropriate geometrical properties. Exploiting this insight, we derive a direct algorithm for constructing lattice phase cycles without numerical searches or the coprimality restrictions. More generally, the resulting phase cycles are mathematically optimal in the strongest sense: no phase cycle of any kind, whether nested, cogwheel or otherwise, can achieve the same selection in fewer acquisitions. 

\section{Phase cycling and the phase torus}

\subsection{Coherence transfer pathways}

\begin{figure}[!t]
    \centering
    \includegraphics[width=0.95\columnwidth]{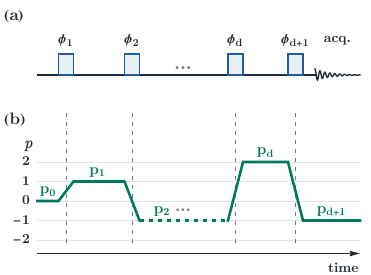}
\caption{Schematic pulse sequence and coherence transfer pathway diagram. (a) The sequence consists of $d+1$ independently phase-controlled pulse sequence blocks. (b) An illustrative pathway through intermediate coherence orders $p_i$. For typical high-field NMR detection the initial and final coherence orders are fixed to $p_{0}=0$ and $p_{d+1}=-1$.}
\label{fig:CTPoverview}
\end{figure}
Consider a typical high-field NMR experiment consisting of $d+1$ pulse sequence blocks with phases $\{\phi_1,\ldots,\phi_{d+1}\}$. Each block itself may consist of several pulses, whose phases are shifted collectively, exploiting the rotational symmetry about the static magnetic field $z$-axis under high-field conditions (see Fig.~\ref{fig:CTPoverview}a). Let $p_i$ denote the coherence order immediately after block $i$ (see Fig.~\ref{fig:CTPoverview}b). Consequently, we assume that the initial and detected coherence orders are fixed to $p_0=0$ and $p_{d+1}=-1$ throughout. The variable part of the coherence transfer pathway is then represented by the vector
\begin{equation}
 \p=(p_1,\ldots,p_d)^{\mathsf T}.
\end{equation}
The set of possible intermediate coherence vectors depends on the spin system and the pulse sequence blocks and is denoted by $K$. In practice, it is convenient to include all coherence orders up to the maximum accessible magnitude $p_{\max}$ common to each interval, yielding
\begin{equation}
    K=\{-p_{\max},-p_{\max}+1,\ldots,p_{\max}\}^{d}.
    \label{eq:coherence_manifold}
\end{equation}
We refer to $K$ as the coherence manifold and distinguish it from the underlying integer space $\Z^d$, which we term coherence space (the space of all conceivable intermediate coherence vectors). The coherence manifold considered here thus constitutes a finite rectangular subset of coherence space, symmetric about the origin.

With the convention that a rotation about the $z$ axis by $\phi$ multiplies a coherence of order $p$ by $\exp(-ip\phi)$, the phase factor associated with a pathway is~\cite{Keeler2010,Levitt2008}
\begin{equation}
 \exp\left[-i\sum_{k=1}^{d+1}(p_k-p_{k-1})\phi_k\right].
 \label{eq:pathphase}
\end{equation}
Following Ref.~\citenum{Levitt2002}, we introduce the relative phases
\begin{equation}
 \theta_i=\phi_i-\phi_{i+1},\qquad i=1,\ldots,d,
 \label{eq:rel}
\end{equation}
and the relative phase vector $\Theta$
\begin{equation}
 \tht=(\theta_1,\ldots,\theta_d)^{\mathsf T}
 \label{eq:rel_vec}.
\end{equation}
Since the initial and final coherence orders are fixed, a common shift of all RF phases introduces the same phase factor for every coherence transfer pathway, which can always be compensated for by an appropriate adjustment of the receiver phase. We therefore set $\phi_{d+1}=0$ without loss of generality. With $p_0=0$ and $\phi_{d+1}=0$, the phase factor in Eq.~\eqref{eq:pathphase} rearranges to
\begin{equation}
    \exp(-i\p^{\mathsf T}\tht),
\end{equation}
such that each intermediate coherence order $p_i$ couples only to the relative phase $\theta_i$. Denoting the signal contribution of pathway $\p$ in the absence of phase shifts by $s_{\p}$, the signal acquired in a single step of the phase cycle is
\begin{equation}
    s(\tht,\phi_{\mathrm{rec}})=e^{-i\phi_{\mathrm{rec}}}\sum_{\p\in K}s_{\p}e^{-i\p^{\mathsf T}\tht},
\end{equation}
where the receiver phase $\phi_{\mathrm{rec}}$ follows the convention of Refs.~\citenum{Levitt2002,Miloushev2018}.
\newline\indent For a desired pathway $\tgt$, setting the receiver phase to
\begin{equation}
    \phi_{\mathrm{rec}}=-\tgt^{\mathsf T}\tht\pmod{2\pi}
\end{equation}
compensates for the phase accumulated along the desired pathway, rendering its signal contribution invariant under variations of the RF phases. The signal averaged over an $N$-step phase cycle is then
\begin{equation}
    \overline{s}=\sum_{\p\in K}s_{\p}R(\p-\tgt),
\end{equation}
where
\begin{equation}
R(\q)=\frac{1}{N}\sum_{j=0}^{N-1}\exp[-i\q^{\mathsf T}\tht_j],\qquad \q=\p-\tgt,
    \label{eq:response}
\end{equation}
is the pathway response of the phase cycle. The objective of phase cycling is to obtain $R(\bm 0)=1$ and $R(\p-\tgt)=0$ for all $\p\in K$ not equal to $\tgt$, such that $\overline{s}=s_{\tgt}$. Phase cycling thus discriminates between coherence transfer pathways but not between spin operators associated with the same pathway.

\subsection{Group structure of phase cycles}

\begin{figure*}[!t]
    \centering
    \includegraphics[width=0.95\textwidth]{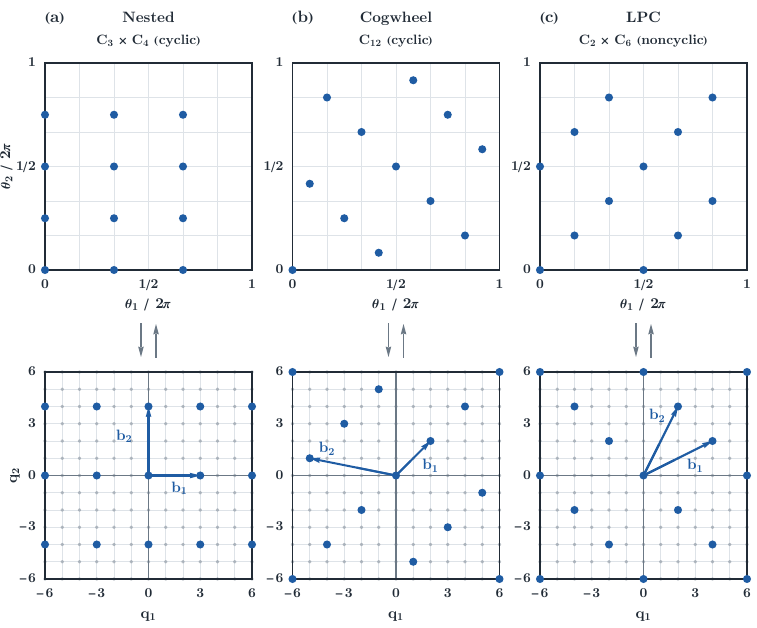}
\caption{Three phase groups of order 12 represented on the two-dimensional phase torus (upper row): (a) a nested phase cycle with independent relative-phase counters of lengths 3 and 4, (b) a cogwheel phase cycle with winding vector $\bm w=(1,5)^{\mathsf T}$ and phase increments $2\pi\bm w/12$, and (c) an LPC phase cycle with independent counters of lengths 2 and 6. The opposite edges of each square are identified. The phase groups in (a) and (b) are cyclic, whereas that in (c) is noncyclic. Note that the upper row displays relative phases (Eq.~\eqref{eq:rel}), not individual RF phases. The lower row shows the corresponding lattice representation of each phase group in coherence space. Grey dots represent integer points in coherence space, blue dots identify the points belonging to the lattice $\Lambda$ and hence the coherence pathway differences that are not suppressed by the phase cycle. Blue arrows indicate a choice of lattice basis vectors $\bvec_1$ and $\bvec_2$. The three phase groups give rise to different lattice geometries, illustrating the correspondence between phase groups and integer lattices.}
\label{fig:groups}
\end{figure*}

Since RF phases are defined modulo $2\pi$, a set of $d$ relative phases specifies a point on a $d$-dimensional torus,
\begin{equation}
    \T^d=(\mathbb R/2\pi\Z)^d.
\end{equation}
Under componentwise addition of phases modulo $2\pi$, the phase torus forms an Abelian group~\cite{Tapp2016}. Many familiar phase cycling schemes exhibit a corresponding group structure: adding any two phase vectors from the phase cycle, modulo $2\pi$, yields another vector belonging to the cycle. Such a set constitutes a finite subgroup of the phase torus. This is illustrated in Fig.~\ref{fig:groups} (top) for $d=2$, where the phase torus is represented by a square with opposite edges identified. A conventional nested phase cycle is generated by independently varying the phases of selected pulse sequence blocks. When nesting is performed in the relative phase coordinates, the resulting phase vectors form a rectangular grid on the torus (Fig.~\ref{fig:groups}a). In contrast, a cogwheel phase cycle is generated by repeated addition of a single phase vector
\begin{equation}
 \tht_j=2\pi j\bm w/N\pmod{2\pi}, \quad j=0, \dots, N-1,
 \label{eq:cog}
\end{equation}
where $\bm w$ is an integer winding vector~\cite{Levitt2002}. Inserting this expression into Eq.~(\ref{eq:response}) gives a nonzero response only when $\q^{\mathsf T}\bm w$ is a multiple of $N$, which is the cogwheel selection rule~\cite{Levitt2002}. Being multiples of a single phase vector, the steps of a cogwheel cycle form a cyclic subgroup of the phase torus (Fig.~\ref{fig:groups}b). 

More generally, any finite phase group can be generated by a set of independent phase increment vectors, such that
\begin{equation}
    \tht_{\bm j}=2\pi\sum_{k=1}^{r}\frac{j_k}{s_k}\bm w_k\pmod{2\pi},\qquad j_k=0,\ldots,s_k-1,
    \label{eq:Th_incr_vectors}
\end{equation}
where $\bm w_k\in\Z^d$ are integer winding vectors in the relative phase coordinates and $s_k$ are the lengths of the corresponding phase counters. Note that our convention differs from that of Levitt and co-workers~\cite{Levitt2002}, who define winding numbers with respect to the individual RF phases rather than the relative phases. The increment vectors $2\pi\bm w_k/s_k$ are chosen to have respective orders $s_k$ on the phase torus and to generate a distinct phase vector for each counter combination. The resulting phase group is isomorphic to the direct product of cyclic groups $C_{s_1}\times\cdots\times C_{s_r}$, where $C_s$ denotes a cyclic group with $s$ elements. The total number of acquisitions is then $N=s_1\cdots s_r$. Although each individual factor is cyclic, the resulting phase group is cyclic if and only if the counter lengths $s_k$ are pairwise coprime, as in Fig.~\ref{fig:groups}a. More generally, independent counters of coprime lengths may always be combined into a single counter. Both conventional nested and cogwheel phase cycles are special cases of this more general construction. Whereas conventional nested phase cycling employs independent counters associated with individual pulse sequence blocks, cogwheel phase cycling employs a single counter ($r=1$) that may simultaneously increment several RF phases. The present formulation combines these features by allowing several independent counters, each of which may simultaneously increment the phases of several pulse sequence blocks. The following lattice representation provides a practical means of designing such phase groups.

\section{Lattice representation of phase cycling}

The identification of phase cycles with finite subgroups of the phase torus allows us to exploit the orthogonality relations of group characters~\cite{Sternberg1994}. For any finite phase group $G\subset\T^d$, summing over the group in Eq.~(\ref{eq:response}) yields either zero or unity. The response is unity precisely when $\q^{\mathsf T}\tht$ is an integer multiple of $2\pi$ for every phase vector $\tht\in G$, and zero otherwise. Importantly, the set of all such vectors $\q$ in the integer space $\Z^d$ forms a $d$-dimensional integer lattice
\begin{equation}
    \Lambda=\{\q\in\Z^d:\q^{\mathsf T}\tht\in 2\pi\Z\ \text{for all }\tht\in G\}.
\end{equation}
Conversely, for any $d$-dimensional integer lattice in $\Z^d$, a finite phase group can be constructed whose pathway response is unity precisely for the vectors belonging to that lattice (Appendix~\ref{app:correspondence}). Whereas the phase group $G$ specifies the RF phase relationships between acquisitions, the corresponding lattice $\Lambda$ identifies the coherence pathway differences that are not suppressed by the phase cycle. This correspondence is illustrated in the lower row of Fig.~\ref{fig:groups}.
\newline\indent The lattice $\Lambda$ can be represented by $d$ linearly independent integer basis vectors $\bvec_1,\ldots,\bvec_d$:
\begin{equation}
    \Lambda=\{B\bm n:\bm n\in\Z^d\},\qquad
    B=(\bvec_1\ \cdots\ \bvec_d).
    \label{eq:lattice}
\end{equation}
We note that the basis vectors need not be mutually orthogonal or normalised, as illustrated in the lower row of Fig.~\ref{fig:groups}. The nested phase cycle in Fig.~\ref{fig:groups}a generates a rectangular lattice, for which the response equals unity whenever $q_1$ and $q_2$ are integer multiples of 3 and 4, respectively. The cogwheel phase cycle in Fig.~\ref{fig:groups}b generates an oblique lattice comprising all integer solutions to $\bm w^{\mathsf T}\q=0\pmod N$. A different oblique lattice is obtained for the noncyclic phase group in Fig.~\ref{fig:groups}c.
\newline\indent The principal advantage of the lattice representation is that it provides direct geometrical insight into the coherence selection properties of a phase group. Specifically, the selected coherence vectors are precisely those lattice points which, after translation to the target, lie within the coherence manifold:
\begin{equation}
    K_{\mathrm{sel}}=(\tgt+\Lambda)\cap K.
    \label{eq:surv}
\end{equation}
In other words, the phase cycle provides a periodically repeating pattern of accepted coherence vectors. Moving the target changes the position of this pattern relative to $K$, whereas changing the phase group changes its geometry. Rather than translating the lattice, it is convenient to translate the coherence manifold itself by introducing
\begin{equation}
    K'=K-\tgt,
\end{equation}
such that the desired coherence vector is represented by the origin. The condition for the exclusive selection of the desired pathway can then be expressed as
\begin{equation}
    \Lambda\cap K'=\{\bm 0\}.
    \label{eq:selection}
\end{equation}
Instead of constructing a phase group directly, we may therefore construct a lattice whose only point within the shifted coherence manifold is the origin and subsequently determine the corresponding phase cycle.

\section{Optimal lattice phase cycling}

\subsection{Lattice volume and optimal phase cycling}

\begin{figure*}[!t]
    \centering
    \includegraphics[width=0.95\textwidth]{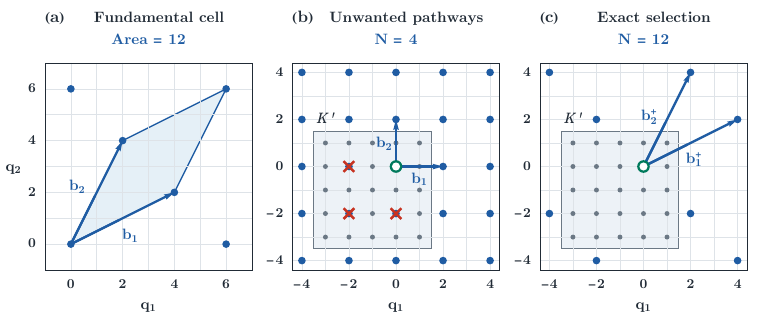}
\caption{Geometrical interpretation of phase cycling in coherence space. (a) Two lattice basis vectors $\bvec_1$ and $\bvec_2$ span a parallelogram defining the fundamental cell of the lattice. Its area determines the number of acquisitions in the corresponding phase cycle. (b,c) Selection of the target coherence vector $\tgt=(1,1)^{\mathsf T}$ from the coherence manifold $K$ with $p_{\mathrm{max}}=2$. Translating the coherence manifold to $K'=K-\tgt$ (shaded region) places the desired pathway at the origin. Grey dots represent possible coherence pathway differences, while blue dots represent lattice points and hence pathway differences that are not suppressed by the phase cycle. The desired pathway is marked in green, and unwanted surviving pathways are indicated by red crosses. (b) A lattice with a small fundamental cell requires only four acquisitions but admits additional lattice points within $K'$. (c) The basis vectors $\bvec_1^+$ and $\bvec_2^+$ obtained from the analytical construction in Eq.~(\ref{eq:columns}) generate the lattice of smallest fundamental cell area whose only point within $K'$ is the origin, thereby achieving isolated selection of the desired pathway with twelve acquisitions.}
\label{fig:lattice}
\end{figure*}

The basis vectors of a lattice span a fundamental cell (a parallelogram in two dimensions for example, Fig.~3a, whose volume is given by $|\det B|$. As demonstrated in Appendix~\ref{app:correspondence}, a phase cycle with the selection properties specified by the lattice can be constructed using precisely
\begin{equation}
    N=|\det B|
    \label{eq:det}
\end{equation}
acquisitions. Shortening the phase cycle reduces the volume of the fundamental cell, packing lattice points more densely until one of them falls within $K'$. As illustrated in Figs.~\ref{fig:lattice}b and \ref{fig:lattice}c, the construction of an optimal phase cycle can thus be approached by finding the lattice of smallest fundamental cell volume satisfying the selection criterion in Eq.~\ref{eq:selection}.
\newline\indent Although this may constitute a difficult geometrical optimisation problem for arbitrary coherence manifolds, an explicit solution can be obtained for the rectangular coherence manifold commonly considered in NMR, in which all intermediate coherence orders up to the prescribed maximum magnitude $p_{\max}$ are included.

\subsection{Construction of an optimal lattice}
\label{sec:constr_opt_lattice}

The construction of optimal lattices can be simplified by a suitable choice of coordinates. We first reflect each coordinate axis for which the target coherence order is negative, so that all target coordinates become non-negative, $t_i\mapsto |t_i|$. Such reflections leave both the original rectangular coherence manifold and the absolute value of the lattice determinant unchanged and therefore do not affect the minimum number of acquisitions. Adapting the parametrisation of Miloushev and Palmer~\cite{Miloushev2018} to the symmetric case considered here, we define
\begin{align}
    h_i&=p_{\max}-|t_i|+1, & u_i&=p_{\max}+|t_i|+1.
    \label{eq:hu}
\end{align}
These quantities are one greater than the distances from the target to the nearer and farther boundaries of the coherence manifold, respectively. In the reflected coordinates, the shifted coherence manifold extends from $-(u_i-1)$ to $h_i-1$ along axis $i$.

An admissible lattice is obtained by taking the basis vectors
\begin{equation}
    \bvec_j^+=h_j\bm e_j+(\bm u-\bm h),
    \label{eq:columns}
\end{equation}
where $\bm e_j$ is the unit vector along axis $j$, and $\bm h$ and $\bm u$ are vectors with components $h_i$ and $u_i$, respectively. Thus, each lattice basis vector is obtained by scaling a standard basis vector and adding a common displacement determined by the position of the target within the coherence manifold, as illustrated in Fig.~\ref{fig:lattice}c. Reflecting the lattice back to the original coordinates gives
\begin{equation}
    B=D\left[\diag(\bm h)+(\bm u-\bm h)\one^{\mathsf T}\right],
    \label{eq:construct}
\end{equation}
where $D$ is a diagonal matrix with entries $-1$ for negative $t_i$ and $+1$ otherwise, and $\one$ is the vector of ones.

The absolute value of the determinant of this basis matrix yields
\begin{equation}
    N_{\min}=\left(\prod_{i=1}^{d} h_i\right)
    \left[1+\sum_{i=1}^{d}\frac{u_i-h_i}{h_i}\right],
    \label{eq:min}
\end{equation}
where $u_i-h_i = 2 |t_i|$. Equation~\eqref{eq:min} coincides with the cycle length put forward by Hughes, Carravetta and Levitt~\cite{Hughes2004}, whose $q_{l^+}$ corresponds to our $h_i$. On the basis of extensive numerical searches, these authors conjectured that the shortest cogwheel cycle has exactly $N_{\mathrm{min}}$ steps when the $h_i$ are pairwise coprime, and at least $N_{\mathrm{min}}$ steps otherwise. Miloushev and Palmer~\cite{Miloushev2018} subsequently derived this expression, and proved that it is optimal among cogwheel cycles when the $h_i$ are pairwise coprime. In that case, the phase cycles obtained from the lattice of Eq.~\eqref{eq:construct} is itself a cogwheel cycle. Its winding vector $\bm w$ has the components $w_i=D_{ii}\prod_{j\neq i}h_j$ (Appendix~\ref{app:cogwheel_relation}), which coincide with the winding number differences predicted in Ref.~\citenum{Hughes2004}.
\newline\indent The lattice construction presented here, however, attains $N_{\mathrm{min}}$ acquisitions irrespective of the coprimality of the $h_i$. For the complete rectangular coherence manifold considered here, fewer than $N_{\mathrm{min}}$ acquisitions cannot select the desired pathway while suppressing all others, {\em no matter} what RF phases of the individual steps are chosen, or whether they form a group. The only assumption is that signals are added with real weights, which includes the equal weights of every conventional phase cycle. Nested and cogwheel cycles are of this type, thus neither can be shorter than  $N_{\mathrm{min}}$. 
\newline\indent Equations~\ref{eq:hu}--\ref{eq:min} as well as both proofs hold true in the more general setting considered by Hughes and co-workers~\cite{Hughes2004}, in which each intermediate interval has its own maximum coherence order $p_i^{\mathrm{max}}$. In particular, this proves the lower bound conjectured in Ref.~\citenum{Hughes2004} when the $h_i$ are not pairwise coprime, a case not covered in Ref.~\citenum{Miloushev2018}. The cogwheel cycles of Ref.~\citenum{Hughes2004} that exceed $N_{\mathrm{min}}$ thus reflect the restriction to cyclic phase groups: the bound is attained as soon as noncyclic groups are admitted.  The corresponding proofs are provided in Appendix~\ref{app:optimality}. 

\subsection{Calculation of the phase cycle}
Once the integer basis matrix $B$ has been constructed, the corresponding phase group consists of all phase vectors satisfying
\begin{equation}
    B^{\mathsf T}\tht=2\pi\bm n,\qquad \bm n\in\Z^d.
\label{eq:phasegroup}
\end{equation}
Multiplying both sides by the inverse of $B^{\mathsf T}$ yields
\begin{equation}
    \tht=2\pi B^{-\mathsf T}\bm n\pmod{2\pi}.
\end{equation}
Thus, the columns of $2\pi B^{-\mathsf T}$ provide a set of phase increment vectors, whose integer linear combinations generate the entire phase group (reduced modulo $2\pi$). 
\newline\indent Although $\bm n$ may take infinitely many integer values, phase vectors that differ by integer multiples of $2\pi$ in their components represent the same element of the phase group. To enumerate the $N=|\det B|$ distinct phase vectors efficiently, one may use the Smith normal form of $B$~\cite{Stanley2016}:
\begin{equation}
 U B V=\diag(s_1,\ldots,s_d)=S,
 \label{eq:snf}
\end{equation}
where $U$ and $V$ are integer matrices with determinant $\pm1$, and the $s_i$ are positive integers that satisfy $s_1\mid s_2\mid \cdots\mid s_d$, that is each $s_i$ divides the next without remainder. The diagonal entries specify the lengths of the independent phase counters. The relative phase vectors are obtained as
\begin{equation}
    \tht=2\pi U^{\mathsf T}S^{-1}\bm j\pmod{2\pi},
    \label{eq:phase}
\end{equation}
where each integer counter $j_i$ runs from $0$ to $s_i-1$. Counter $i$ thus steps the relative phases in increments of $2\pi/s_i$ times the $i$th row of $U$, and a pathway difference $\bm q$ is retained if and only if it satisfies a cogwheel-type selection rule for every counter,
\begin{equation}
    (U\bm q)_i\equiv0\pmod{s_i}, \quad i=1,\dots, d.
\end{equation}
All $\prod_i s_i=|\det B|$ distinct phase vectors are thus obtained by systematically stepping through these finite counter ranges, eliminating the need for the numerical searches traditionally employed in cogwheel phase cycling~\cite{Levitt2002,Hughes2004}. We note that if at most one $s_i$ exceeds unity, the resulting phase cycle is a cogwheel phase cycle. If several $s_i$ exceed unity, the phase group is noncyclic and cannot be generated by a single cogwheel counter. This distinction is illustrated by the examples below.

The RF phases are recovered from the relative phases in Eq.~(\ref{eq:rel}) by setting $\phi_{d+1}=0$ and summing backwards:
\begin{equation}
    \phi_k=\sum_{i=k}^{d}\theta_i,\qquad
    \phi_{\mathrm{rec}}=-\tgt^{\mathsf T}\tht
    \pmod{2\pi}.
    \label{eq:rf}
\end{equation}
The above provides a direct algorithm for constructing an optimal phase table for the rectangular coherence manifold. The procedure is summarised in pseudocode in Alg.~\ref{alg:lpc}.

\begin{algorithm}[t]
\caption{Construction of an optimal lattice phase cycle}
\label{alg:lpc}
\begin{algorithmic}[1]

\Require Target coherence vector $\tgt$, coherence bound $p_{\max}$
\Ensure RF and receiver phase table

\State $d \gets \dim(\tgt)$

\Comment{Construct the lattice basis}

\State $D\gets I_d$
\For{$i=1,\ldots,d$}
    \State $h_i \gets p_{\max}-|t_i|+1$
    \State $u_i \gets p_{\max}+|t_i|+1$
    \State $D_{ii} \gets -1$ if $t_i<0$, otherwise $+1$
\EndFor

\State $B \gets D[\diag(\bm h)+(\bm u-\bm h)\one^{\mathsf T}]$
\State $N \gets |\det B|$

\Comment{Determine the independent phase counters}

\State Compute the Smith normal form $UBV=S$
\State $(s_1,\ldots,s_d)\gets\diag(S)$

\Comment{Generate the phase table}

\ForAll{$\bm j\in\prod_{i=1}^{d}\{0,\ldots,s_i-1\}$}

    \State $\tht\gets 2\pi U^{\mathsf T}S^{-1}\bm j\pmod{2\pi}$

    \State $\phi_{d+1}\gets 0$

    \For{$i=d,\ldots,1$}
        \State $\phi_i\gets(\theta_i+\phi_{i+1})\pmod{2\pi}$
    \EndFor

    \State $\phi_{\mathrm{rec}}\gets-\tgt^{\mathsf T}\tht\pmod{2\pi}$

    \State Append $(\phi_1,\ldots,\phi_{d+1},\phi_{\mathrm{rec}})$ to phase table

\EndFor

\State \Return Phase table containing $N$ rows

\end{algorithmic}
\end{algorithm}

\section{Illustrative examples}

\begin{figure*}[!t]
    \centering
    \includegraphics[width=0.95\textwidth]{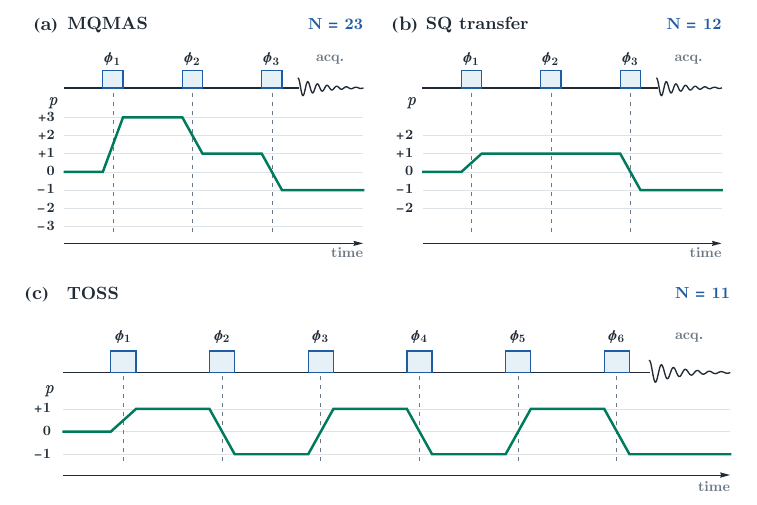}
    \caption{Schematic pulse sequences and selected coherence transfer pathways for three of the illustrative examples. (a) Multiple-quantum magic-angle spinning (MQMAS) spectroscopy, (b) single-quantum coherence transfer, and (c) five-inversion-pulse total suppression of spinning sidebands (TOSS). $N$ denotes the minimum number of acquisitions required for selection of the specified coherence transfer pathway from the complete coherence manifold. Pulse timings and shapes are schematic.}
    \label{fig:examplesctp}
\end{figure*}

To illustrate the practical implications of LPC, we consider the three examples in Fig.~\ref{fig:examplesctp}. These demonstrate both the recovery of established optimal cogwheel phase cycles and the advantages of LPC beyond the coprimality conditions imposed by the analytical construction of Miloushev and Palmer~\cite{Miloushev2018}. The latter is illustrated by the single-quantum coherence transfer example, for which the mathematical optimum cannot be attained by cogwheel phase cycling but is accessible through a noncyclic phase group. The Mathematica notebook used to generate and verify the phase cycles is provided as supplementary material.

\subsection{Multiple-quantum magic-angle spinning spectroscopy}

As a first example, we consider a three-block multiple-quantum magic-angle spinning (MQMAS) experiment for a spin-$3/2$ nucleus, which was used by Levitt and co-workers to introduce cogwheel phase cycling~\cite{Levitt2002}. The desired coherence transfer pathway (Fig.~\ref{fig:examplesctp}a) is
\begin{equation}
    0\rightarrow+3\rightarrow+1\rightarrow-1,
\end{equation}
corresponding to the excitation of triple-quantum coherence, its conversion to single-quantum coherence and subsequent inversion to generate a second-order quadrupolar echo. With $p_{\max}=3$ and $\tgt=(3,1)^{\mathsf T}$, Eq.~(\ref{eq:hu}) yields $\bm h=(1,3)^{\mathsf T}$ and $\bm u=(7,5)^{\mathsf T}$. The corresponding optimal lattice basis is
\begin{equation}
    B=\begin{pmatrix}
        7&6\\
        2&5
    \end{pmatrix},
\end{equation}
with $|\det B|=23$ and Smith normal form $S=\diag(1,23)$. The resulting phase group is therefore cyclic. Using Eq.~\eqref{eq:rf}, one possible implementation of the phase cycle is given by
\begin{equation}
\frac{(\phi_1,\phi_2,\phi_3,\phi_{\mathrm{rec}})}{2\pi}
    =\frac{j}{23}(4,1,0,-10),
    \label{eq:MQMAS_ex}
\end{equation}
where $j=0,\ldots,22$ and all phases are taken modulo $2\pi$. In the notation of Ref.~\citenum{Levitt2002} this is the cogwheel cycle $\mathrm{COG}23(4,1,0;-10)$, which is exactly the cycle $\mathrm{COG}23(3,0,-1;-11)$ reported there up to a common shift of all RF and receiver phases. The lattice construction thus directly recovers the optimal 23-step cogwheel phase cycle previously obtained by Levitt and co-workers~\cite{Levitt2002} and constructed analytically by Miloushev and Palmer~\cite{Miloushev2018}.

\subsection{Single-quantum coherence transfer}
\label{sec:single_quantum}

The manipulation of a spin state by a pulse sequence block need not be accompanied by a change in coherence order. For example, a pulse sequence block may redistribute coherence between coupled spins whilst retaining the total coherence order. To illustrate the advantages of LPC in such situations, we consider a three-block experiment on a system of two coupled spin-$1/2$ nuclei (Fig.~\ref{fig:examplesctp}b), with the desired coherence transfer pathway
\begin{equation}
    0\rightarrow+1\rightarrow+1\rightarrow-1.
\end{equation}
With $p_{\max}=2$ and $\tgt=(1,1)^{\mathsf T}$, we obtain $\bm h=(2,2)^{\mathsf T}$ and $\bm u=(4,4)^{\mathsf T}$, yielding
\begin{equation}
    B=\begin{pmatrix}
        4&2\\
        2&4
    \end{pmatrix},
    \qquad N_{\min}=12.
    \label{eq:example12}
\end{equation}
The corresponding phase group and lattice are illustrated in Figs.~\ref{fig:groups}c and \ref{fig:lattice}c, respectively. In contrast to the multiple-quantum example, the Smith normal form is now $S=\diag(2,6)$, corresponding to the noncyclic phase group $C_2\times C_6$. The phase cycle therefore requires two independent counters, $a=0,1$ and $b=0,\ldots,5$. One possible implementation of the relative phase vectors is
\begin{equation}
    \frac{\tht}{2\pi}=
    \begin{pmatrix}
        a/2-b/3\\
        b/6
    \end{pmatrix}.
\end{equation}
The corresponding RF and receiver phases are obtained from Eq.~(\ref{eq:rf}),
\begin{equation}
    \frac{(\phi_1,\phi_2,\phi_3,\phi_{\mathrm{rec}})}{2\pi}
    =\left(\frac{a}{2}-\frac{b}{6},\frac{b}{6},0,\frac{a}{2}+\frac{b}{6}\right).
    \label{eq:12table}
\end{equation}
The complete phase table is given in Table~\ref{tab:phases}. We note that, although two independent counters are employed, the RF phase $\phi_1$ depends on both counters. The phase cycle thus combines features of conventional nested and cogwheel phase cycling, but does not belong to either of these two classes.

\begin{table}[t]
    \caption{Twelve-step LPC for the selection of the coherence transfer pathway $0\rightarrow+1\rightarrow+1\rightarrow-1$. All phase entries are given in units of $60^\circ$ and are reduced modulo 6.}
    \label{tab:phases}
    \begin{ruledtabular}
        \begin{tabular}{rrrrrrr}
            Scan & $a$ & $b$ & $\phi_1$ & $\phi_2$ & $\phi_3$ & $\phi_{\mathrm{rec}}$\\
            \hline
            1  & 0 & 0 & 0 & 0 & 0 & 0\\
            2  & 0 & 1 & 5 & 1 & 0 & 1\\
            3  & 0 & 2 & 4 & 2 & 0 & 2\\
            4  & 0 & 3 & 3 & 3 & 0 & 3\\
            5  & 0 & 4 & 2 & 4 & 0 & 4\\
            6  & 0 & 5 & 1 & 5 & 0 & 5\\
            7  & 1 & 0 & 3 & 0 & 0 & 3\\
            8  & 1 & 1 & 2 & 1 & 0 & 4\\
            9  & 1 & 2 & 1 & 2 & 0 & 5\\
            10 & 1 & 3 & 0 & 3 & 0 & 0\\
            11 & 1 & 4 & 5 & 4 & 0 & 1\\
            12 & 1 & 5 & 4 & 5 & 0 & 2\\
        \end{tabular}
    \end{ruledtabular}
\end{table}

The shortest cogwheel phase cycle selecting the same pathway from the same coherence manifold requires 14 acquisitions (e.g., $\mathrm{COG}14(5,6,0;9)$, using the notation of Ref.~\citenum{Levitt2002}), whereas conventional nested phase cycling requires a minimum of 16 acquisitions (two of the three blocks stepped independently in increments of $90^\circ$). The twelve-step LPC therefore represents an improvement over both approaches. This example illustrates that the restriction to a cyclic phase group in cogwheel phase cycling may prevent the construction of an optimal phase cycle, even for experiments involving relatively few pulse sequence blocks.

\subsection{Total suppression of spinning sidebands}

As an example involving a larger number of independently phase-controlled pulse sequence blocks, we consider the total suppression of spinning sidebands (TOSS) experiment~\cite{Dixon1981,Dixon1982,Dixon1982TOSS}. Specifically, we consider its five-inversion-pulse variant~\cite{Song1993}, for which the application of cogwheel phase cycling was previously investigated by Ivchenko and co-workers~\cite{Ivchenko2003}. For isolated spin-$1/2$ nuclei, the desired coherence transfer pathway consists of alternating positive and negative single-quantum coherence orders (Fig.~\ref{fig:examplesctp}c):
\begin{equation}
    0\rightarrow+1\rightarrow-1\rightarrow+1\rightarrow-1\rightarrow+1\rightarrow-1.
\end{equation}
With $p_{\max}=1$ and $\tgt=(1,-1,1,-1,1)^{\mathsf T}$, we obtain $h_i=1$ and $u_i=3$ for all five intermediate coherence orders. Equation~(\ref{eq:min}) therefore immediately yields $N_{\min}=11$. The second and fourth axes are reflected, $D=\mathrm{diag}(1,-1,1,-1,1)$, and the optimal lattice basis is 
\begin{equation}
    B=D
    \begin{pmatrix}
        3&2&2&2&2\\
        2&3&2&2&2\\
        2&2&3&2&2\\
        2&2&2&3&2\\
        2&2&2&2&3
    \end{pmatrix}.
\end{equation}
Since the corresponding phase group has prime order, it is necessarily cyclic. One possible implementation of the phase cycle is given by
\begin{equation}
    \frac{(\phi_1,\phi_2,\ldots,\phi_6,\phi_{\mathrm{rec}})}{2\pi}
    =\frac{j}{11}(1,0,1,0,1,0,-5),
\end{equation}
where $j=0,\ldots,10$ and all phases are taken modulo $2\pi$. The lattice construction thus recovers the known eleven-step cogwheel phase cycle, $\mathrm{COG}11(0,1,0,1,0,1;6)$ of Ref.\citenum{Levitt2002}, without requiring a numerical search. The two cycles only differ in the order of steps and by a common shift of all RF and receiver phases.

More generally, for pathways involving only intermediate coherence orders of maximum magnitude, all $h_i$ are unity and Eq.~(\ref{eq:min}) reduces to
\begin{equation}
    N_{\min}=1+2dp_{\max}.
\end{equation}
Under these conditions, the minimum phase cycle length therefore increases only linearly with the number of intermediate coherence orders, and the constructed phase cycle is always a cogwheel cycle. The relative phases are given by
\begin{equation}
\tht_j= 2\pi j  D \bm 1/ N_\mathrm{min},
\end{equation}
where further details are given in Appendix~\ref{app:cogwheel_relation}.

\subsection{Comparison of phase cycle lengths}
\begin{table*}[t]
    \caption{Comparison of minimum phase cycle lengths for the coherence transfer pathways considered in this work. The initial and final coherence orders are omitted from $\tgt$. All comparisons refer to the same complete coherence manifold determined by $p_{\max}$.}
    \label{tab:comparison}
    \begin{ruledtabular}
        \begin{tabular}{llccccc}
            Experiment & $\tgt$ & $p_{\max}$ & Nested & Cogwheel & LPC & LPC phase group\\
            \hline
            MQMAS & $(3,1)$ & 3 & 30$^{*}$ & 23 & 23 & $C_{23}$\\
            single-quantum transfer & $(1,1)$ & 2 & 16 & 14 & 12 & $C_2\times C_6$\\
            TOSS & $(1,-1,1,-1,1)$ & 1 & 75 & 11 & 11 & $C_{11}$\\
            double-quantum excitation (Ref.~\citenum{Hughes2004}) & $(2,2)$ & 3 & 30 & 22 & 20 & $C_2 \times C_{10}$
        \end{tabular}
    \end{ruledtabular}
    $^{*}$For the MQMAS case, the nested phase cycle was determined by exhaustive search rather than conventional design, reducing the number of steps from 35 to 30. The exhaustive search results in three individual counters: $(2,5,3)$, instead of $(1,7,5)$ for a conventionally designed nested phase cycle.
\end{table*}

Table~\ref{tab:comparison} compares the minimum number of acquisitions required by conventional nested, cogwheel and lattice phase cycling for the examples considered above. The table also includes the double quantum pathway 
\begin{equation}
    0\rightarrow+2\rightarrow+2\rightarrow-1, \quad \text{with} \quad p_{\max}=3,
\end{equation}
which is the only entry in Table~1 of Ref.~\citenum{Hughes2004} for which the shortest cogwheel cycle exceeds the conjectured length. 

For MQMAS and TOSS, where $h_i$ are pairwise coprime, LPC recovers the known optimal cogwheel solutions. The central result of Table~\ref{tab:comparison} concerns the two remaining cases, in which LPC is strictly shorter than both nested and cogwheel phase cycling: 12 steps against 14 and 16 for the single-quantum coherence transfer example, and 20 steps against 22 and 30 for the double quantum pathway. In both cases $h_1=h_2=2$, so that the $h_i$ are not coprime. The analytical construction of Miloushev and Palmer~\cite{Miloushev2018} therefore does not apply, and an exhaustive search confirms that no cogwheel cycle of length $N_{\min}$ exists: the optimum can only be reached with a noncyclic phase group. For the single quantum example this is the group $C_2\times C_6$ of Sec.~\ref{sec:single_quantum}. For the second pathway, it is $C_2 \times C_{10}$, realised by example through  $(\phi_1, \phi_2, \phi_3, \phi_{\mathrm{rec}})=(180^\circ a + 72^\circ c, 36^\circ c, 0, -144^\circ c)$ with $a=0,1$ and $c=0, \dots, 9$.

Taken together, these examples demonstrate the generality of lattice phase cycling. The same analytical procedure recovers established optimal phase cycles and identifies more efficient solutions where conventional approaches are insufficient, irrespective of the number of intermediate coherence orders or the complexity of the desired pathway.

\section{Conclusions and Outlook}

Lattice phase cycling (LPC) provides a unified geometrical framework for coherence transfer pathway selection in NMR, encompassing conventional nested and cogwheel phase cycling as special cases. The principal advantage of this formulation is its conceptual simplicity: the construction of a phase cycle is reduced to finding a lattice with suitable geometrical properties. For complete rectangular coherence manifolds, the geometrical formulation leads to a direct algorithm for constructing mathematically optimal phase cycles without the need for numerical searches. Optimality holds in the strongest sense: {\em no phase cycle of any kind, whether or not its phases form a group, can select the desired pathway in fewer than $N_{\mathrm{min}}$ acquisitions}. The cycle length conjectured by Hughes, Carravetta and Levitt~\cite{Hughes2004} and derived by Miloushev and Palmer~\cite{Miloushev2018} for pairwise coprime $h_i$, thus emerges as a universal lower bound, which lattice phase cycles attain in every case and cogwheel phase cycles only in some. Since nested and cogwheel cycles are themselves lattice phase cycles, LPC never requires more acquisitions than either, and it can require fewer than both in some cases, even for experiments with only three pulse sequence blocks.
\newline\indent 
Although the present treatment has focused on symmetric rectangular coherence manifolds with a common maximum order, neither the lattice construction or proof of optimality relies on this symmetry. Both can readily be extended to asymmetric rectangular coherence manifolds of the type considered by Miloushev and Palmer~\cite{Miloushev2018}, including situations in which the accessible coherence orders differ between intermediate intervals. For sparse coherence manifolds, the LPC construction remains valid but is no longer guaranteed to be optimal~\cite{Miloushev2018}. The selection criterion of Eq.~\eqref{eq:selection} nevertheless continues to apply, and reduces the problem to finding the lattice of smallest determinant that avoids a finite set of points. A general solution to this problem remains open.
\newline\indent Beyond single-pathway selection, the geometrical formulation provides a natural starting point for the systematic construction of phase cycles retaining multiple coherence transfer pathways, particularly pairs of inversion-related pathways commonly encountered in multidimensional NMR spectroscopy. The framework may also prove useful for the separate recovery of pathway contributions through multiplex phase cycling~\cite{IvchenkoMultiplex2003} or domain-coloured coherence transfer~\cite{Beaton2022}. The group structure of LPC also offers a systematic means of combining RF phase cycling with pulsed magnetic field gradients~\cite{Jerschow1998,Mitschang1999}, whereby individual cyclic factors of the phase group may be replaced by gradient-based coherence selection under suitable experimental conditions. Replacing the cyclic factor of largest order offers the greatest potential reduction in the number of acquisitions. A more comprehensive treatment of these extensions is left for future work.
\newline\indent Although introduced here in the context of NMR, the underlying principles of LPC are not specific to nuclear spin systems and may also find applications in other areas of spectroscopy in which phase cycling is employed, notably pulsed electron paramagnetic resonance and multidimensional optical spectroscopy~\cite{Gemperle1990,Tian2003,Jayachandran2024}.

\section*{Supplementary Material}

See the supplementary material for a Mathematica notebook implementing the analytical construction of lattice phase cycles.

\begin{acknowledgments}
The authors thank Karl Landheer (Regeneron
Genetics Center), Malcolm H. Levitt and Mohamed Sabba for useful discussions and Google LLC for financial support.
\end{acknowledgments}

\section*{Author Declarations}

\subsection*{Conflict of Interest}

The authors have no conflicts to disclose.

\subsection*{Author Contributions}

\textbf{J. Haslehurst:} Formal analysis (equal); Methodology (equal); Validation (equal); Visualization (equal); Writing -- original draft (equal); Writing -- review \& editing (equal).

\textbf{C. Bengs:} Conceptualization (lead); Formal analysis (equal); Methodology (equal); Validation (equal); Visualization (equal); Writing -- original draft (equal); Writing -- review \& editing (equal).

Both authors contributed equally to this work.

\subsection*{Use of Artificial Intelligence}

The authors acknowledge the use of Gemini 4 Argon and Gemini 4 Carbon to assist in resolving gaps in the mathematical proof of optimality, particularly the box construction in Appendix~\ref{app:lower_bound}.
The resulting mathematical arguments were independently verified by the authors, who take full responsibility for their validity.

\section*{Data Availability Statement}

The data that support the findings of this study are available within the article and its supplementary material.

\appendix
\section{Correspondence between phase groups and integer lattices}
\label{app:correspondence}

In this appendix, we demonstrate how finite phase groups give rise to $d$-dimensional integer lattices in coherence space and how phase groups can be constructed from such lattices, where the number of acquisitions is given by the fundamental cell volume.

For a phase group $G$ of order $N=s_1\cdots s_r$, the counter representation introduced in the main text Eq.~\eqref{eq:Th_incr_vectors} ensures that $N\tht\in2\pi\Z^d$ for every $\tht\in G$, since $N/s_k$ is an integer for each counter. Consequently, for any integer vector $\q\in\Z^d$,
\begin{equation}
    (N\q)^{\mathsf T}\tht=\q^{\mathsf T}(N\tht)\in2\pi\Z
    \qquad\text{for all }\tht\in G.
\end{equation}
By the definition of $\Lambda$, every such vector $N\q$ is therefore an element of $\Lambda$. In particular, $\Lambda$ contains the $d$ linearly independent vectors $N\bm e_i$, where $\bm e_i$ denotes the $i$th Cartesian unit vector. Since $\Lambda$ is closed under addition and negation, it is a $d$-dimensional integer lattice.

Conversely, consider a $d$-dimensional integer lattice with basis matrix $B$. Since every lattice vector can be written as $\q=B\bm n$ with $\bm n\in\Z^d$, we seek the phase vectors $\tht$ that satisfy
\begin{equation}
    \q^{\mathsf T}\tht=\bm n^{\mathsf T}B^{\mathsf T}\tht\in2\pi\Z
    \qquad\text{for all }\bm n\in\Z^d.
\end{equation}
This condition is equivalent to $B^{\mathsf T}\tht\in2\pi\Z^d$. To determine the phase vectors satisfying this condition, we make use of the Smith normal form~\cite{Stanley2016}
\begin{equation}
    UBV=S,
\end{equation}
where $U$ and $V$ are unimodular integer matrices (i.e., integer matrices with determinant $\pm1$), and $S=\diag(s_1,\ldots,s_d)$ is a diagonal matrix with positive integer entries, each of which divides the next without remainder. Expressing $B$ in terms of these matrices yields
\begin{equation}
    B^{\mathsf T}\tht=V^{-\mathsf T}SU^{-\mathsf T}\tht\in2\pi\Z^d.
\end{equation}
The inverses of $U$ and $V$ are also integer matrices (as follows from the adjugate formula for matrix inversion). Multiplication by $V^{\mathsf T}$ therefore preserves the integer-vector condition in both directions, such that
\begin{equation}
    SU^{-\mathsf T}\tht=2\pi\bm j,\qquad \bm j\in\Z^d.
\end{equation}
Solving for $\tht$ gives
\begin{equation}
    \tht=2\pi U^{\mathsf T}S^{-1}\bm j
    =2\pi\sum_{k=1}^{d}\frac{j_k}{s_k}\bm w_k
    \pmod{2\pi},
    \label{eq:snfphases}
\end{equation}
where $\bm w_k$ denotes the $k$th column of $U^{\mathsf T}$. Since the winding vectors $\bm w_k$ have integer entries, increasing any counter $j_k$ by its length $s_k$ leaves the phase vector unchanged modulo $2\pi$. Consequently, it is sufficient to restrict each counter to the values $j_k=0,\ldots,s_k-1$. Counters with $s_k=1$ then contribute identically zero to the phase vector and may be omitted. Relabelling the remaining $r$ nontrivial counters recovers the counter representation in Eq.~\eqref{eq:Th_incr_vectors}.

Two counter combinations $\bm j$ and $\bm j'$ generate the same phase vector if and only if
\begin{equation}
    \sum_{k=1}^{r}\frac{j_k-j_k'}{s_k}\bm w_k\in\Z^d.
\end{equation}
Since the winding vectors are columns of the unimodular integer matrix $U^{\mathsf T}$, an integer vector can only be obtained from such a linear combination if all its coefficients are integers. Hence, $(j_k-j_k')/s_k$ must be an integer for each $k$. Since the counter values are restricted to $0,\ldots,s_k-1$, this is only possible if $j_k=j_k'$ for every $k$. Each counter combination thus corresponds to a unique element of the constructed phase group $G$, and counting the counter combinations is therefore equivalent to counting the elements of the phase group. Consequently,
\begin{equation}
    |G|=\prod_{k=1}^{r}s_k=|\det S|=|\det B|,
\end{equation}
where the last equality follows from the unimodularity of $U$ and $V$. Hence, the number of acquisitions in the constructed phase cycle equals the fundamental cell volume of the lattice.

Finally, inserting the phase vectors in Eq.~\eqref{eq:snfphases} into the defining condition for $\Lambda$ yields $S^{-1}U\q\in\Z^d$, or equivalently $\q\in B\Z^d$, confirming that the constructed phase group has precisely the selection properties specified by the original lattice.

\section{Proof of optimality of the lattice construction}
\label{app:optimality}

In this appendix, we demonstrate that the lattice construction introduced in Sec.~\ref{sec:constr_opt_lattice} satisfies the coherence selection criterion and attains the minimum possible number of acquisitions for the complete rectangular coherence manifold considered in the main text. We will work in the reflected coordinate system, defined at the start of Sec.~\ref{sec:constr_opt_lattice}, in which all components of the target coherence vector are non-negative. For notational convenience, we retain the symbols $\Lambda$ and $K'$ for the lattice and shifted coherence manifold in these coordinates.
 
\subsection{Selectivity of the constructed lattice}

\begin{figure*}[!t]
    \centering
    \includegraphics[width=0.9\textwidth]{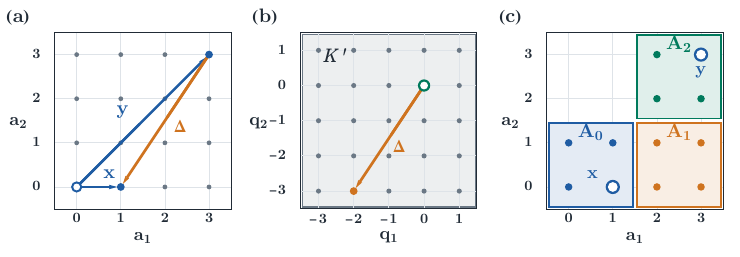}
    \caption{Geometrical illustration of the auxiliary set $A$ used in the optimality proof. (a) Two integer vectors $\bm x$ and $\bm y$ and their difference $\bm\Delta=\bm x-\bm y$. (b) The difference vector $\bm\Delta$ lies within the shifted coherence manifold $K'$. (c) Construction of the auxiliary set $A$ from three disjoint rectangular blocks $A_0$, $A_1$ and $A_2$ for the example considered in Fig.~\ref{fig:lattice}, with $\bm h=(2,2)^{\mathsf T}$ and $\bm u=(4,4)^{\mathsf T}$. The open circles identify the two vectors considered in (a). The blocks are arranged such that, for any two distinct elements of $A$, at least one of the two possible directed differences belongs to $K'$.}
    \label{fig:staircase}
\end{figure*}

We first demonstrate that, in the reflected coordinate system, the lattice generated by the basis matrix
\begin{equation}
    B_+=DB=\diag(\bm h)+(\bm u-\bm h)\one^{\mathsf T},
\end{equation}
whose columns are the vectors of Eq.~\eqref{eq:columns}, contains no lattice point within $K'$ other than the origin.
\newline\indent Recall that, in the reflected coordinate system, $K'$ extends from $-(u_i-1)$ to $h_i-1$ along axis $i$, as shown in Fig.~\ref{fig:lattice}b and Fig.~\ref{fig:lattice}c. An arbitrary lattice vector $\q=B_+\bm z$, with $\bm z\in\Z^d$, has components
\begin{equation}
    q_i=h_i z_i+(u_i-h_i)s,
\end{equation}
where
\begin{equation}
    s=\sum_{j=1}^{d}z_j.
\end{equation}
For any nonzero integer vector $\bm z$, three cases may be distinguished.

If $s>0$, at least one component $z_i$ must be positive. We further note that both $s$ and $z_i$ are integers and, by definition Eq~\eqref{eq:hu}, $u_i\geq h_i$. The corresponding component of the lattice vector then satisfies
\begin{equation}
    q_i\geq h_i+(u_i-h_i)=u_i.
\end{equation}
Hence, $\q$ lies outside $K'$, whose largest value along axis $i$ is $h_i-1 <u_i$.

If $s<0$, at least one component $z_i$ must be negative. For the corresponding component of the lattice vector it then follows that
\begin{equation}
    q_i\leq-h_i-(u_i-h_i)=-u_i.
\end{equation}
Again, $\q$ lies outside $K'$, whose smallest value along axis $i$ is $-(u_i-1)>-u_i$.

Finally, if $s=0$ and $\bm z\neq\bm 0$, at least one component $z_i$ must be positive, since the components of $\bm z$ sum to zero. For this component,
\begin{equation}
    q_i=h_i z_i\geq h_i,
\end{equation}
so that $\q$ also lies outside $K'$.

Thus, every {\em nonzero} vector of the constructed lattice lies outside the shifted coherence manifold, and the selection criterion
\begin{equation}
    \Lambda\cap K'=\{\bm 0\}
\end{equation}
is satisfied. Since the origin in $K'$ corresponds to the target coherence vector $\tgt$ in $K$, the desired coherence transfer pathway is selected exclusively.

\subsection{Optimality of the constructed phase cycle}
\label{app:lower_bound}
Having established that the lattice given by Eq.~\eqref{eq:construct} satisfies the coherence selection criterion, we now demonstrate that the corresponding phase cycle requires the minimum possible number of acquisitions. To this end, we consider the general class of phase cycles consisting of $N$ relative phase vectors $\bm\Theta_j$ with real weights $\alpha_j$, subject to the normalisation condition $\sum_{j=0}^{N-1}\alpha_j=1$ and the requirement of exclusive selection of the desired coherence transfer pathway,
\begin{equation}
    \sum_{j=0}^{N-1}\alpha_j\exp(-i{\bm q}^{\mathsf T}\bm\Theta_j)=0
    \label{eq:selection_condition_appendix}
\end{equation}
for every {\em nonzero} ${\bm q}\in K'$. The phase cycles considered in the main text are of equal weights, $\alpha_j=1/N$, reflected in Eq.~\eqref{eq:response}.

To exploit this condition in establishing a lower bound on $N$, it is useful to express the nonzero vectors ${\bf q}$ as differences between integer vectors. To this end, we construct an auxiliary set $A$ of integer vectors such that
\begin{equation}
    \sum_{j=0}^{N-1}\alpha_j\exp[-i({\bf x}-{\bf y})^{\mathsf T}\bm\Theta_j]
    =\delta_{{\bf x},{\bf y}}
    \label{eq:aux_condition}
\end{equation}
for all ${\bf x},{\bf y}\in A$. For $\bm x = \bm y$, Eq.~\eqref{eq:aux_condition} is the normalisation condition. For $\bm x \neq \bm y$, Eq.~\eqref{eq:aux_condition} follows from Eq.~\eqref{eq:selection_condition_appendix} if $\bm x - \bm y \in K'$. Moreover, since the weights are real, the left hand side of Eq.~\eqref{eq:selection_condition_appendix} for $-\q$ is the complex conjugate of that for $\bm q$, such that Eq.~\eqref{eq:aux_condition} also holds for $\bm y - \bm x \in K'$. It is therefore sufficient that the difference between any two distinct elements of $A$, in at least one of the two possible orders, belongs to the shifted coherence manifold $K'$
\begin{equation}
    {\bf x}-{\bf y}\in K'
    \quad\text{or}\quad
    {\bf y}-{\bf x}\in K'.
\end{equation}
This property is illustrated geometrically in Figs.~\ref{fig:staircase}a and \ref{fig:staircase}b. As demonstrated below, the number of elements in such a set provides a lower bound on the number of acquisitions required for exclusive selection of the desired pathway.

To construct such a set, we consider the union $A=\bigcup_{k=0}^{d}A_k$ of $d+1$ rectangular blocks of integer vectors, as illustrated in Fig.~\ref{fig:staircase}c for $d=2$. The explicit coordinates of these blocks may be given as follows. The first block is defined as
\begin{equation}
    A_0=\prod_{i=1}^{d}\{0,\ldots,h_i-1\},
\end{equation}
whereas the remaining blocks, indexed by $k=1,\ldots,d$, are given by
\begin{equation}
\begin{aligned}
    A_k=
    \prod_{i=1}^{k-1}\{u_i-h_i,\ldots,u_i-1\}
    &\times\{h_k,\ldots,u_k-1\}
    \\
    &\times\prod_{i=k+1}^{d}\{0,\ldots,h_i-1\}.
\end{aligned}
\end{equation}
The blocks are pairwise disjoint, for $k<l$, the $l$'th coordinate of every vector $A_k$ is smaller than $h_l$, whereas every vector in $A_l$ is atleast $h_l$ (see Fig.~\ref{fig:staircase}c)

We first consider two distinct vectors belonging to the same block $A_k$. For $k=0$, the absolute difference between their $i$'th coordinates cannot exceed $h_i-1$, such that both directed differences belong to $K'$ (recall that $h_i\leq u_i$). For $k>0$, the same argument applies to all coordinates except the $k$'th. By ordering the two vectors such that their difference in the $k$'th coordinate is nonpositive, this difference lies between $-(u_k-h_k-1)$ and zero and hence within the corresponding bounds of $K'$. Thus, for any two distinct vectors belonging to the same block, at least one of the two directed differences belongs to $K'$.

We next consider two vectors ${\bf x}\in A_k$ and ${\bf y}\in A_l$ belonging to different blocks, with $k<l$. From the definitions of the blocks, the $i$'th coordinate of ${\bf x}$ cannot exceed that of ${\bf y}$ by more than $h_i-1$. Moreover, since all coordinates of both vectors lie between zero and $u_i-1$, their difference in the $i$'th coordinate cannot be smaller than $-(u_i-1)$. Consequently,
\begin{equation}
    -(u_i-1)\leq x_{i}-y_{i}\leq h_i-1
\end{equation}
for all $i$, and hence ${\bf x}-{\bf y}\in K'$. Together with the preceding argument, this establishes the required difference property for any two distinct elements of $A$.

Thus, whether two distinct vectors belong to the same block or to different blocks, at least one of the two directed differences belongs to $K'$. Having established the required property of $A$, we now determine its size. Since the constituent blocks are pairwise disjoint, the number of elements of $A$ is simply the sum of the numbers of elements of the individual blocks,
\begin{equation}
\begin{aligned}
    |A|&=\sum_{k=0}^{d}|A_k|\\
    &=\prod_{i=1}^{d}h_i+
    \sum_{k=1}^{d}(u_k-h_k)\prod_{\substack{i=1\\i\neq k}}^{d}h_i\\
    &=\left(\prod_{i=1}^{d}h_i\right)
    \left(1+\sum_{k=1}^{d}\frac{u_k-h_k}{h_k}\right).
\end{aligned}
\end{equation}
This expression coincides with the number of acquisitions required by the constructed phase cycle, i.e., $|A|=|\det B|=N_{\mathrm{min}}$ (Eq.~\eqref{eq:min}).

Having constructed a set $A$ with the required difference property, we can now establish that its size provides a lower bound on the number of acquisitions. To this end, we introduce the $|A|\times N$ matrix $E$ with elements
\begin{equation}
    E_{{\bm x},j}=\exp(-i{\bm x}^{\mathsf T}\bm\Theta_j),
\end{equation}
where the rows are indexed by the elements of $A$ in an arbitrary order, and the diagonal matrix 
\begin{equation}
    W=\operatorname{diag}(\alpha_0,\ldots,\alpha_{N-1}).
\end{equation}
The element $(EWE^\dagger)_{{\bm x},{\bm y}}$ of the matrix product is precisely the left-hand side of Eq.~\eqref{eq:aux_condition}. Consequently,
\begin{equation}
    EWE^{\dagger}=I_{|A|},
\end{equation}
where $I_{|A|}$ denotes the identity matrix of dimension $|A|$. Since the rank of the product on the left-hand side cannot exceed the number of columns of $E$, we obtain
\begin{equation}
    |A|=\operatorname{rank}(EWE^{\dagger})\leq N.
\end{equation}
As the constructed lattice gives rise to a phase cycle requiring precisely $|\det B|=|A|$ acquisitions, this lower bound is attained, completing the proof of optimality.

\section{Explicit relationship to cogwheel phase cycles}
\label{app:cogwheel_relation}
In this appendix we show that the lattice construction reduces to a cogwheel phase cycle whenever the $h_i$ are pairwise coprime. As before, we work in the reflected coordinate system. 

Consider the integer winding vector $\bm w^+$ with components
\begin{equation}
    w_i^+=\prod_{j\neq i}h_j,
\end{equation}
and the corresponding cogwheel phase cycle
\begin{equation}
    \tht_j=2\pi j\bm w^+/ N_{\mathrm{min}}
    \pmod{2\pi},
\end{equation}
where $j=0,\ldots,N_{\mathrm{min}}-1$. Using the basis vectors in Eq.~\eqref{eq:columns} and noting that $h_k w_k^+=\prod_i h_i$, we obtain
\begin{equation}
    (\bm w^+)^{\mathsf T}\bm b_k^+
    =\prod_{i=1}^{d}h_i+\sum_{i=1}^{d}(u_i-h_i)w_i^+
    =N_{\mathrm{min}},
\end{equation}
where the last equality follows from Eq.~\eqref{eq:min}. Consequently, $(\bm b_k^+)^{\mathsf T}\tht_j$ is an integer multiple of $2\pi$ for every basis vector and every step of the cogwheel cycle. By Eq.~\eqref{eq:phasegroup}, all phase vectors of the cogwheel cycle therefore belong to the phase group of the constructed lattice.

Since the constructed phase group contains precisely $N_{\mathrm{min}}$ elements, the cogwheel cycle generates the entire group if its phase vectors are distinct. By our assumption of pairwise coprime $h_i$, the components of $\bm w^+$ share no common prime factor, ensuring that all $N_{\mathrm{min}}$ phase vectors are distinct. The constructed phase group is therefore cyclic.

Reflecting back to the original coordinates changes the signs of the corresponding winding numbers, yielding
\begin{equation}
    w_i=D_{ii}\prod_{j\neq i}h_j.
\end{equation}
These are precisely the winding numbers predicted in Ref.~\citenum{Hughes2004}. For the MQMAS example, $\bm h=(1,3)^{\mathsf T}$ yields $\bm w=(3,1)^{\mathsf T}$, in agreement with Eq.~\eqref{eq:MQMAS_ex}. If all $h_i$ are unity, the winding vector reduces to $\bm w=D\bm 1$, as in the TOSS example.

\nocite{*}
\bibliography{aipsamp}

\end{document}